\documentclass[10pt]{article}
\usepackage[margin=1in]{geometry}
\usepackage{amsmath,amssymb}
\usepackage{booktabs}
\usepackage{graphicx}
\usepackage{subcaption}
\usepackage{xcolor}
\usepackage{hyperref}
\usepackage{microtype}
\usepackage{siunitx}
\usepackage{float}
\usepackage{authblk}
\usepackage{wrapfig}
\usepackage{float}
\usepackage{multirow}

\title{Compact Transformer Models for Muon Hit Filtering}
\author[1,2,3]{Nadezhda Dobreva}
\author[1,5]{Stefan Eder}
\author[1]{Maria Carnesale}
\author[1]{Rimsky Rojas Caballero}
\author[2,3]{Sascha Caron}
\author[4]{Verena Martinez Outschoorn}
\author[5]{Oliver Kortner}
\affil[1]{CERN, Geneva, Switzerland}
\affil[2]{National Institute for Subatomic Physics (Nikhef), Amsterdam, The Netherlands}
\affil[3]{High-Energy Physics, Radboud University, Nijmegen, The Netherlands}
\affil[4]{University of Massachusetts, Amherst, USA}
\affil[5]{Max Planck Institute, Munich, Germany}
\date{}

\begin{document}

\maketitle  

\begin{abstract}
    A typical experiment in high-energy physics requires the reconstruction of particle trajectories and the identification of particles. This process often starts with discriminating signal from background detector hits, so that a trajectory can be accurately fit and the particle’s track parameters can be extracted. Particle track reconstruction is also required for the FPGA-based hardware trigger of the experiments at the High Luminosity Large Hadron Collider. In this work, we propose a machine learning solution for the task of signal pattern recognition, based on a Transformer architecture.

    Specifically with the aim of finding a compact architecture deployable both for offline and online tracking, we present a Transformer encoder utilized as a binary classifier that can handle variable size events and filter out contaminating background hits. Two novel features enhance the performance of the model: distance-based attention masking for inserting a locality prior, and location encoding that enables the model to learn the detector geometry. 

    The proposed architecture is evaluated on the use case of muon reconstruction in the Muon Spectrometer of the ATLAS experiment. The presence of large radiation-background in the ATLAS Muon Spectrometer requires an efficient separation of background and muon hits. A fast simulation of an idealized Muon Spectrometer is used to evaluate the Transformer performance. This approach achieves 98\% signal efficiency and 99\% background rejection rates at the event-level in offline tracking, and a factor of 10 increase in signal purity compared to the unprocessed event.
\end{abstract}


\section{Introduction}
The goal of High Energy Physics (HEP) experiments is understanding the fundamental constituents of matter and their interactions. In large accelerators such as the LHC at CERN, particles are collided at extreme energies to replicate Big Bang conditions and study the smallest building blocks of matter and the forces that govern them. At the LHC, two counter-rotating bunches of protons are brought into collision, i.e., a bunch crossing (BC), every 25~ns. The particles generated in a collision, or an \textit{event}, pass through layers of detectors. As the particles traverse the detectors, they leave behind charges that are recorded as points in space, also called \textit{hits}. These hits are later used to reconstruct the trajectories of the particles that left them behind, enabling the determination of the particle's momentum and its identification.  

The particle track reconstruction task is often split into multiple stages, relying on different detector subsystems. In the case of the Muon Spectrometer of ATLAS, muons are the main charged particles traversing the full spectrometer with a reconstructuble track, but background radiation is also present. Therefore, the challenge lies in isolating raw muon signals from background and the pipeline is as follows: filtering out background hits, fitting a segment through the remaining signal hits, and finally estimating the muon's momentum.

\subsection{Drift Tube Chambers of the ATLAS Muon Spectrometer}
Particle detectors can be broadly classified according to the medium of ionization, with solid state and gaseous detectors being two important classes. 
In particular, gaseous detectors are widely used in particle-physics experiments, such the ATLAS Muon Spectrometer's Monitored Drift Tubes (MDT)~\cite{aad2008atlas}, the PANDA Straw Tube Tracker at FAIR~\cite{erni2009physics} and the Gas Electron Multipliers at CMS~\cite{chatrchyan2008cms}. 

\begin{figure}[H]
    \centering
    \includegraphics[width=0.8\linewidth]{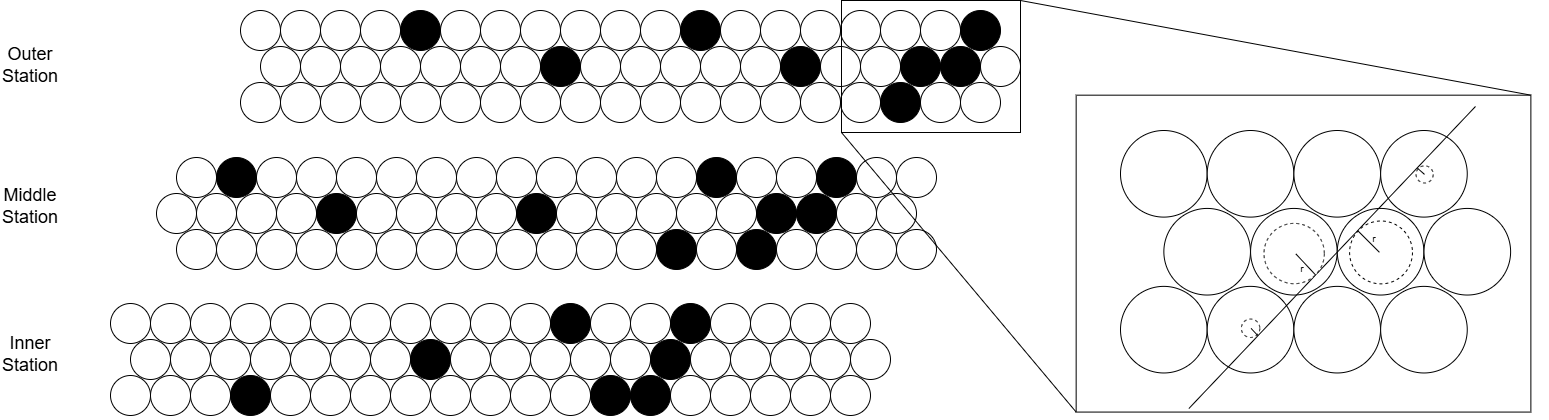}
    \caption{A simplified sketch of a sector with three stations: inner, middle, and outer. Tubes with a recorded hit are colored in black. In the enlarged cross-section of tubes, the muon track is visualized alongside the drift radii of each tube hit by a muon.}
    \label{fig:mdt}
\end{figure}

The ATLAS Muon Spectrometer has a cylindrical geometry with the so-called barrel region built around the beam axis. The barrel is split into 16 azimuthal MDT sectors. Each sector contains three layers of stations, located at roughly 2.5~m distance from each other. They operate in an average magnetic field of 0.5~T created by a toroidal magnet system, which allows ATLAS to measure muon momenta with high precision.
Each MDT sector contains multiple layers of gas drift tubes, which record the ionization produced when a charged particle traverses the gas-filled volume~\cite{hilke2020gaseous}. The particle ionizes the gas, releasing electrons which drift towards the tube center, ionizing more gas molecules in the process. The resulting free electrons are collected by an anode wire in the center and measured by the detector readout -- when the electric pulse is detected, a hit is recorded by that tube. 
A schematic in Figure~\ref{fig:mdt} visualizes an example of a sector and its recorded hits.

Given the collection of hits recorded in a sector, track reconstruction algorithms can associate hits originating from the same muon and reconstruct its trajectory, from which track parameters such as momentum and direction of flight can be determined. 
This reconstruction has a number of challenges: the presence of cavern background obscuring signal, missing hits or false positives due to hardware malfunctions or fluctuations, or particles originating from secondary vertices and pile-up. 
Moreover, in gas tube detectors ambiguity is introduced given that the recorded hits are not precise points in space, but a crude tube location, or, if the time of the muon is know, the drift radius that the electrons traversed to reach the tube wire. The reconstruction task is all the more difficult to solve for online trigger applications: the collisions occur every 25~ns, far too frequently to record every event, necessitating the need for a real-time selection system, the trigger, which determines whether the event contains interesting physics and should be kept. For muons, that means the discriminating signal from background and fitting of a track has to happen in just a couple of microseconds using limited processing resources. 

Another challenge arising from working with MDTs specifically comes from very high background rates. Drift tubes are slow detectors that can take up to 800~ns to record a hit. Therefore, ensuring that the full muon track has been recorded leads to the trigger algorithm processing all hits recorded over the maximum drift time of the drift tubes, i.e., over a few dozen bunch crossings.
Especially with the LHC soon entering its High Luminosity stage, the amount of collisions every 25~ns will increase to as high as 140-200 (2-5x more than the current setting), consequently increasing the detector occupancy, particle origin vertices and event contamination further \cite{aberle2020high}.

\subsection{Machine Learning for Tracking}
Machine Learning (ML) algorithms are explored more and more often as an appealing method to solve the challenges of particle tracking. Traditional reconstruction methods, such as the Kalman Filter \cite{Lantz:2020:SPTR} and Hough Transform \cite{atlas2016muon} rely on explicitly defined algorithms and heuristics, while a key advantage of ML is its ability to learn patterns and relationships directly from data. 
This reduces the need for explicitly modeling relevant features and enables the learning of complex and highly non-linear relationships between detector measurements that may be difficult to capture by hand-crafted rules \cite{hatfield2021data}. Furthermore, neural networks can be implemented on dedicated specialized hardware, such as GPUs, which further enable highly parallel and low-latency processing.

The benefits of ML algorithms are becoming increasingly more evident with the transition of the LHC into its High-Luminosity (HL) phase. The expectation is an increase in density of detector hits and event complexity due to higher pile-up, and the computational requirements of track reconstruction are thus expected to also increase beyond what can be accommodated by existing approaches. ML-based tracking methods have consequently received increasing attention as a potential means of addressing these challenges.

There are already numerous ML models successfully designed for HEP tasks. For instance, a Transformer-based algorithm, GN2, classifies particle jets based on the flavour of their particle composition in ATLAS~\cite{aad2026transforming}. Furthermore, ML finds application in charged particle track reconstruction in the densely populated innermost pixel detector as a more efficient alternative to the traditional combinatorial algorithms~\cite{van2025transformers, atlas2024computational, caron2026alphahits}. 

There are also already efforts when it comes to using ML for muon tracking in gaseous detectors. For instance, a Graph Neural Network (GNN) for muon track reconstruction is proposed in Ref.~\cite{akram2025application}. 
They build a graph given detector hits, and conduct edge classification, followed by a clustering algorithm for segment extraction. 
GNNs are additionally utilized to determine whether muon buckets contain no, one or multiple tracks~\cite{ATL-DAQ-PUB-2025-004}. 
A similar GNN is explored in Ref.~\cite{renusch2026vision}, who also develop a Vision Transformer model for end-to-end muon reconstruction. This architecture first filters out background hits, and then regresses the track parameters of the muons. 
To reduce the high costs of the large attention matrix computation in the filtering stage, the hits are ordered in the azimuthal angle $\phi$ and a sliding window attention mask is applied. The Vision Transformer developed totals 1.4 million parameters.

\subsection{A Compact Transformer Model}
In this paper, we present a Transformer implementation specifically for the task of identifying signal hits and filtering out background for the drift tube detectors of the ATLAS Muon Spectrometer. 
In contrast to previous work in the literature~\cite{renusch2026vision, ATL-DAQ-PUB-2025-004}, we aim to develop a simple and compact model with minimal latency and resource costs. The goal is to design a high-performing algorithm that works well for offline applications but also has the possibility of online deployment at trigger time, where Field-Programmable Gate Arrays (FPGAs) necessitate an efficient and fast implementation. 
Similarly to the aforementioned GNNs, we focus on the first part of the muon track reconstruction, i.e., finding muon patterns which can later be used for the derivation of track parameters, instead of developing a full end-to-end model like the Vision Transformer. 

Furthermore, we combine the strengths of both architectures: the powerful attention function of the Transformer and the geometric elements of the GNN. We develop a Transformer-based algorithm that employs two key mechanics novel for the task, namely location encoding and distance-based masking, to enable the model to leverage the relative location of hits with respect to each other and their proximity to one another. We set up an easily generalizable framework and validate it on our simulated data that assumes HL-LHC conditions.

The rest of the paper is structured as follows: the simulated dataset, proposed Transformer architecture and evaluation metrics are described in Section~\ref{methods}, the results of the models on the hit- and event-level are presented in Section~\ref{results}, and conclusions are drawn in Section~\ref{discussion}.

\section{Methodology}\label{methods}
In this work, we aim to perform a pattern recognition task, specifically determining whether recorded MDT hits are background or signal, i.e., originating from a muon. For that, we consider a Transformer-based architecture that accepts the hits recorded in a given sector and outputs a per-hit classification. In the next subsections, we elaborate on the data generation, the model design and figures of merit for performance evaluation.

\subsection{Data Generation}
We simulate the High-Luminosity detector response of a single MDT sector from the ATLAS muon barrel system, which provides for a realistic and experimentally relevant environment.
To analyze algorithmic developments in a most challenging scenario, this arbitrary MDT sector consists only of chambers with the highest amount of tubes per layer of all chamber-types of that specific station \cite{Wotschack:1072147}, including six chambers in each station.
One simplification of our fast simulation is the ideal and uniform toroidal magnetic field, following $\frac{1}{r}$ where $r$ is the radial detector coordinate.

\begin{figure}[H]
    \centering
    \includegraphics[width=0.8\linewidth]{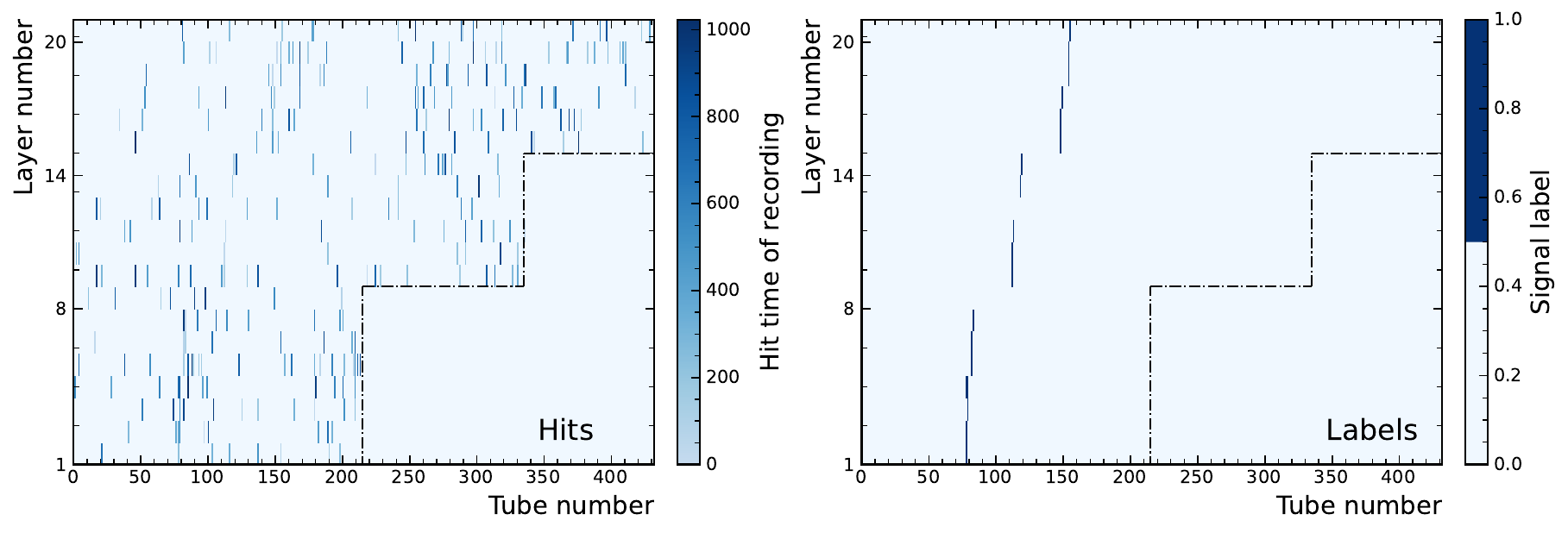}
    \caption{A sector readout for a single event. The sector, made of 20 layers total, is structured into three stations: inner (layers 1-8, comprising 216 tubes each), middle (layers 9-14, 336 tubes each) and outer (layers 15-20, 432 tubes each). On the left, the full event is visualized, with both signal and background hits. On the right, only the signal muon hits are highlighted.}
    \label{fig:detector_layout}
\end{figure}

The sector contains 20 layers of tubes, organized into three stations: inner (8 layers), middle (6 layers) and outer (6 layers). The number of tubes per layer also varies: in the inner station there are 216, in the middle station 336, and in the outer station 432.
Visualizations of the detector geometry and example detector response are presented in Figure \ref{fig:detector_layout}.

The data sample consists of 1M events, 50\% of which contain a single muon. The events represent a time span of 800~ns or 32 bunch crossings, which is equivalent to the maximum drift time of an MDT. This time needs to be considered to certainly have received all muon hits from the detector. 
The background hits, originating from noise and event contamination, are sampled from a Poisson distribution with rates expected for the ATLAS High-Luminosity stage \cite{CERN-LHCC-2017-017}. 
The muon hits are derived simulating muons in the momentum range of [10, 100] GeV in a perfect toroidal magnetic field, proportional to $\frac{1}{r}$. For every hit, we have the layer number and tube number in which it was recorded. Additionally, we receive timing information per hit, which corresponds to when the electrical signal arrives at the detector electronics. This comprises the time the muon passed through the tube, and the time the electrons took drifting from the ionization points to the anode wire.

\begin{figure}[H]
    \centering
    \includegraphics[width=0.4\linewidth]{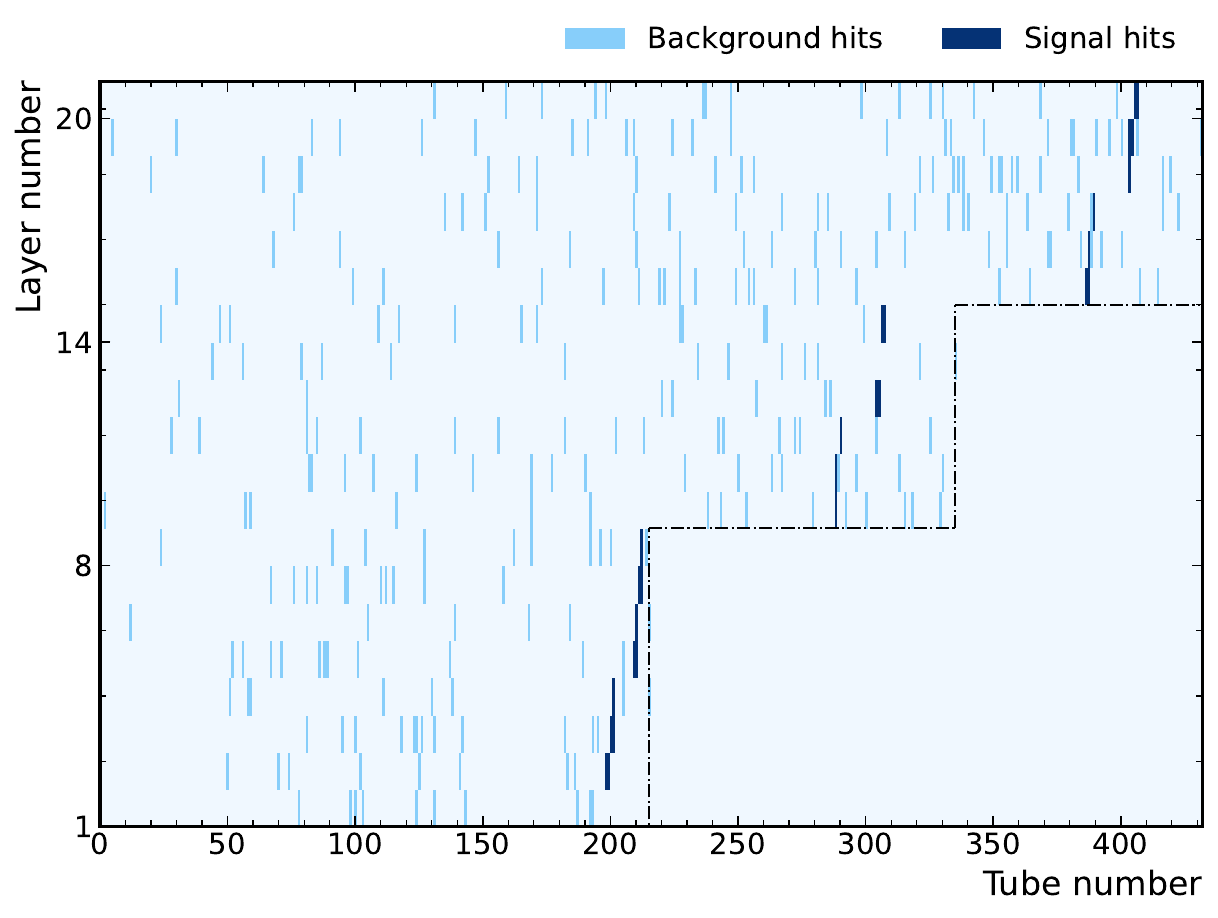}
    \includegraphics[width=0.4\linewidth]{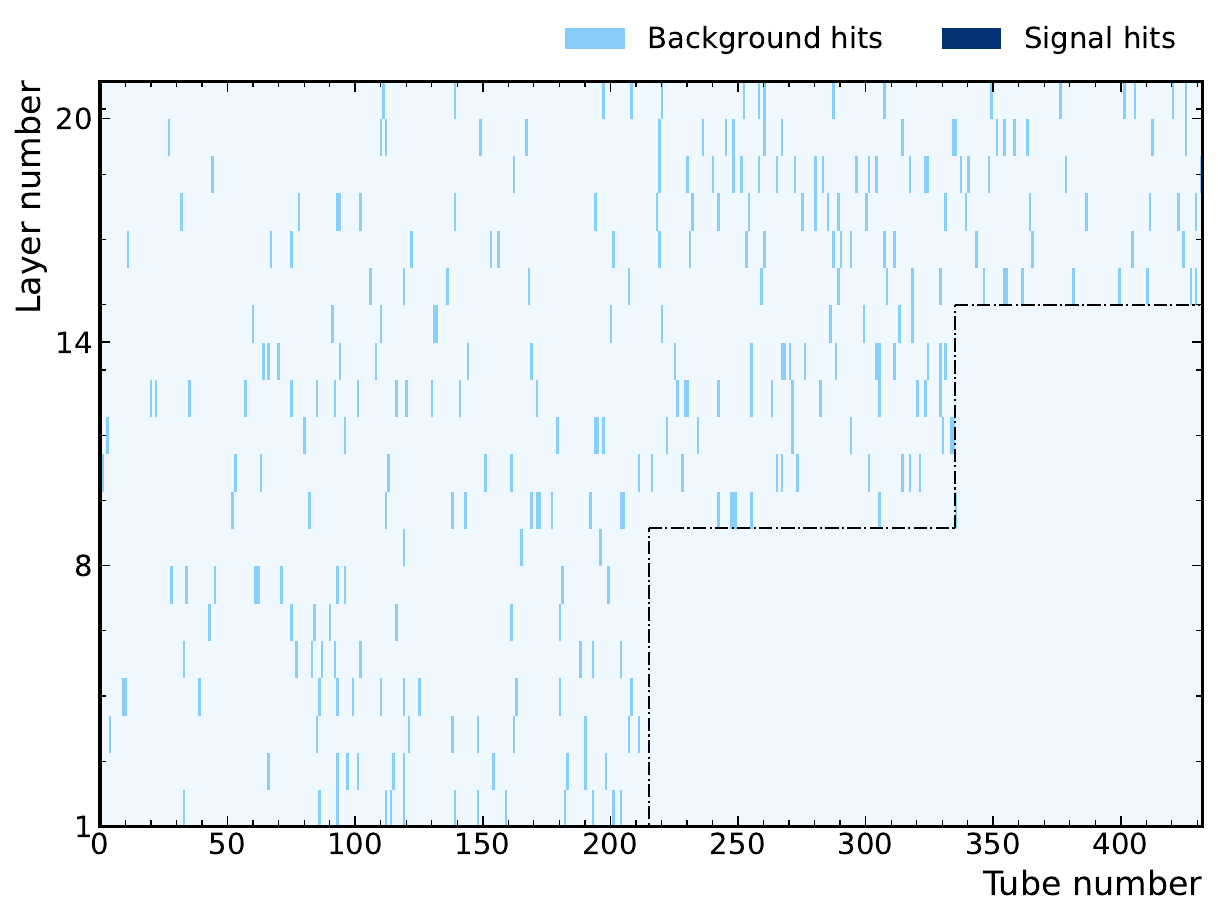}\\
    \includegraphics[width=0.4\linewidth]{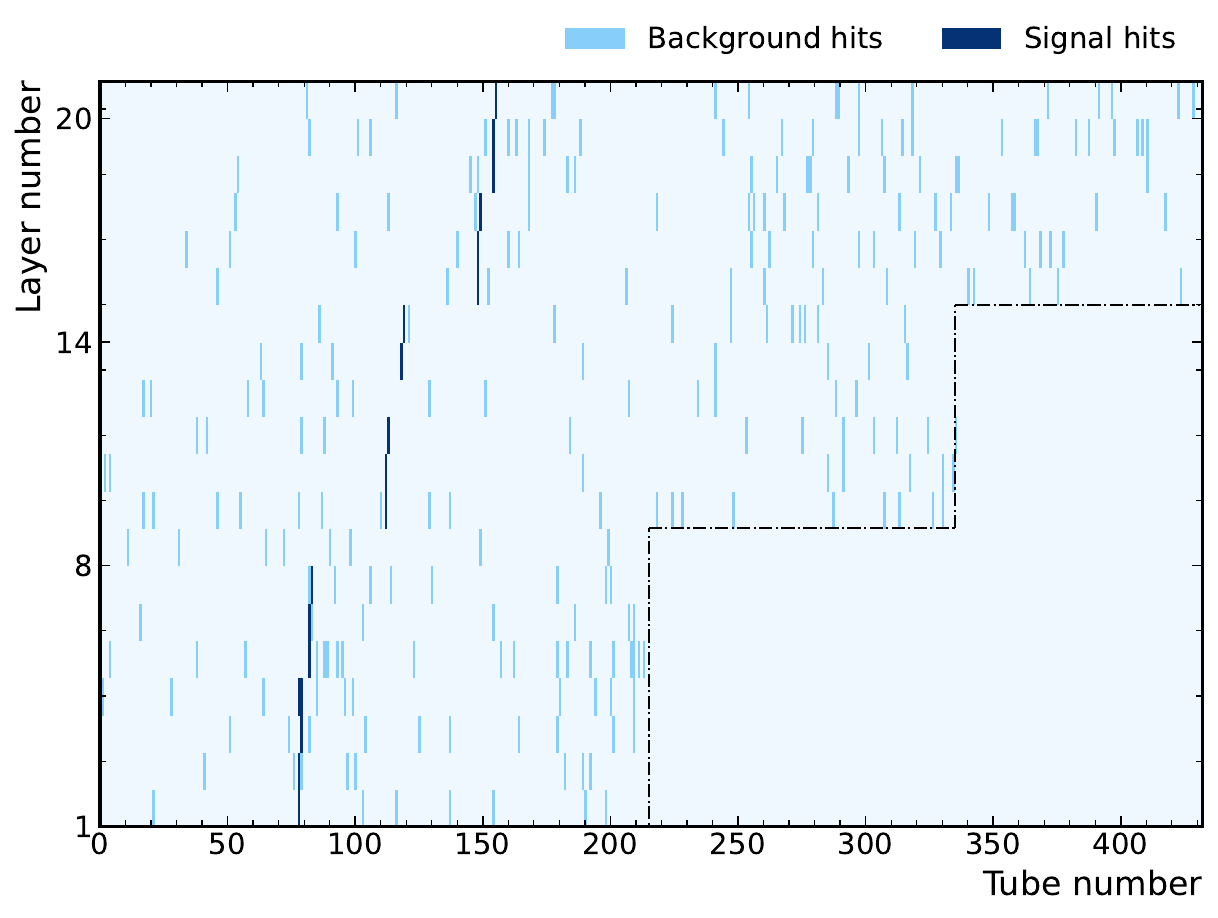}
    \includegraphics[width=0.4\linewidth]{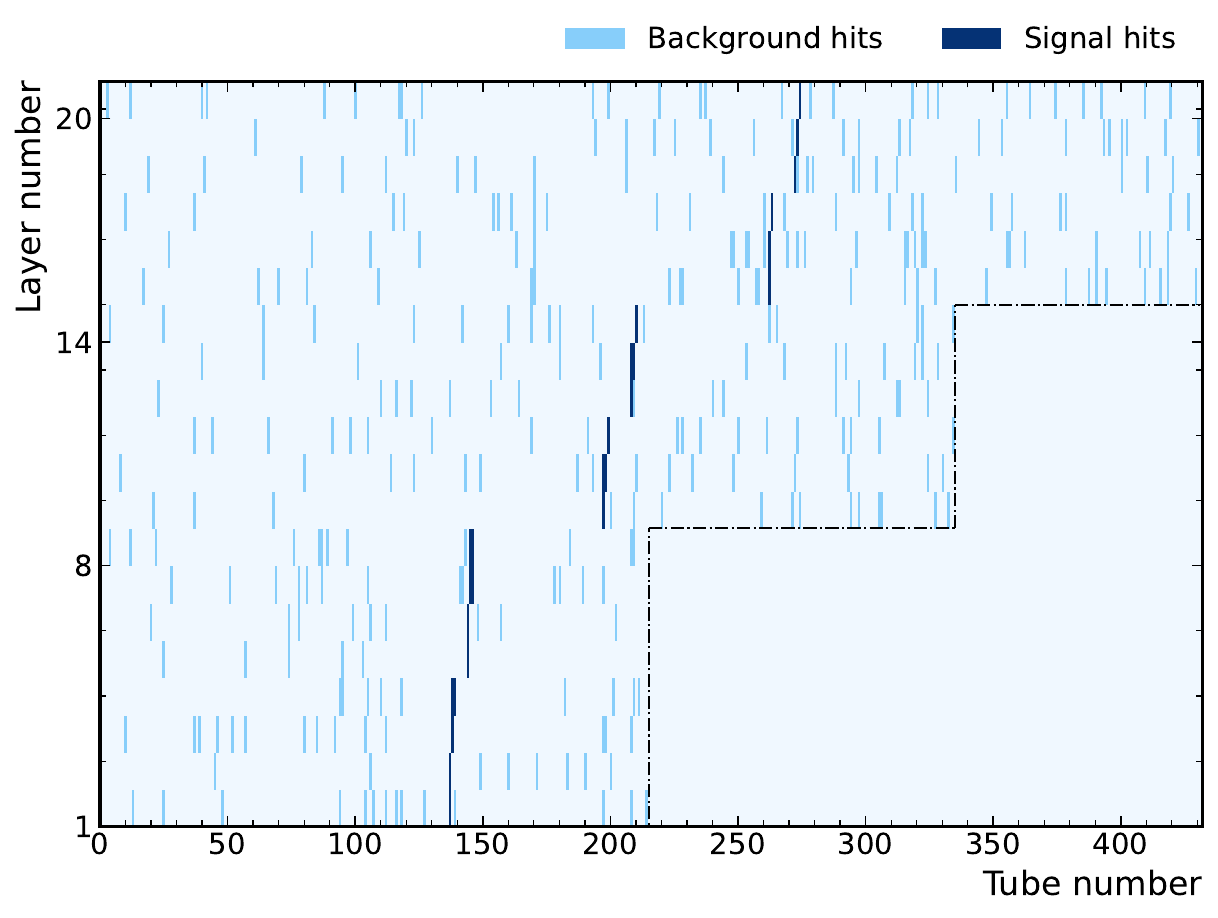}
    \caption{Four example events from the train set, three of which contain a muon track and one is background-only. Hits produced by muons are labeled as signal hits.}
    \label{fig:events}
\end{figure}

Per event, there are on average 314 ($\pm20$) hits recorded, 303 ($\pm17$) of which background and 22 ($\pm3$) signal.
A few example events are displayed in Figure \ref{fig:events}. 
We split the sample into 80/10/10 for training, validation and hold-out set for testing, and ensure that the ratio of background-only and signal-containing events is 50/50 in all three sets.

\subsection{Transformer for Muon Filtering}
\subsubsection{Transformer Architecture Basics}
The Transformer is a deep learning architecture which models pair-wise relationships between elements in sequential data with the help of the attention mechanism \cite{vaswani2017attention}. 
The original architecture consists of two parts: encoder and decoder, but in this work only the encoder is being used. 
The Transformer encoder's input consists of a sequence of tokens, each of which gets mapped to a learned higher-dimensional embedding first. 
Positional encoding is optionally applied to incorporate the location of the tokens within the input sequence into their individual representations. 
Following that, the token embeddings are fed into the encoder part of the Transformer, which performs a one-to-one mapping between the tokens and learned hidden representations. 

The most important part of the encoder is the attention mechanism, the purpose of which is to insert the context of the entire input sequence into the representations of every token. 
However, with the help of attention masking, tokens can be stopped from attending to certain other tokens, usually for the purpose of inserting an inductive bias. 
Each token computes attention weights over the representations of the other tokens, determining their contributions to its updated representation. Tokens more relevant to each other have higher attention weights and contribute more strongly to the resulting weighted sum.
Multi-head attention extends this mechanism by processing through multiple attention heads in parallel, which allows the model to capture relationships between tokens in different representation subspaces.

Note that for an input sequence with length $N$, a single attention head computes a $N\times N$ matrix of pair-wise attention scores.
Therefore, the memory required to store these scores and the computational cost of the attention operations scale quadratically with sequence length.
This scaling can demand substantial memory and computation, limiting the applicability of standard full self-attention in resource-constrained environments.

\newpage
\begin{wrapfigure}{r}{4cm}
\vspace{-2cm}
\caption{Diagram of the proposed Transformer Encoder architecture.}\label{fig:architecture}
\centering
\includegraphics[scale=0.25]{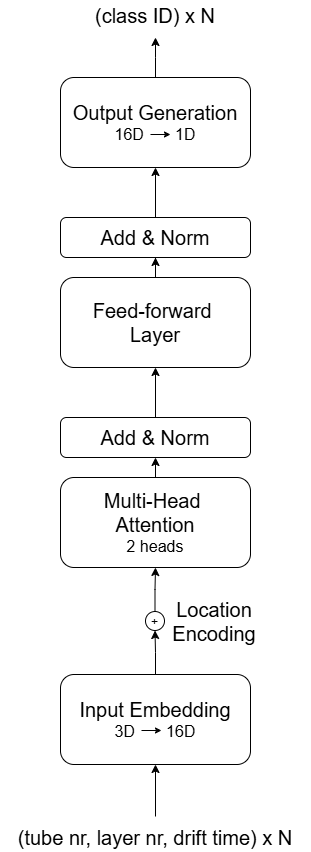}
\end{wrapfigure}
\subsubsection{Transformer Encoder as Muon Hit Classifier}
In the specific application of discriminating signal muon from background hits, we design a binary classifier Transformer encoder. 
It learns a one-to-one mapping between the hits (represented by layer number, tube number, and time), and a class label: 0 for background and 1 for signal. The input features are normalized before being passed on to the model. 

The Transformer encoder-only binary classifier we design is a simple and small model, consisting of a single encoder block. 
The input is first mapped to a 16-dimensional representation, which is then processed by a 2-head attention layer and a feedforward network with hidden dimension $d_{model}=16$. A visual diagram of the full architecture is presented in Figure \ref{fig:architecture}.

With the goal of high performance with minimal compute and cost in mind, we train three models to specialize on the station-level instead of one model for the full sector. This reduces the computational and memory cost of the attention matrix. 
On the sector level, a full event has on average over 300 hits, but on the station-level the average number of hits is reduced to between 110 and 170, reducing the size of the attention matrix by a factor of five or more.
Furthermore, most trigger algorithms do not have access to the full sector data at once, but work in logical units just like the station-level Transformer.

\paragraph{Location encoding.} Positional encoding is not utilized, given that the ordering of the recorded hits is not necessarily meaningful. However, inspired by positional encoding, we develop the \textit{location encoding} mechanism. 
In order to help the model learn how the different hits are located with respect to each other and differentiate between distinct detector locations, location encoding embeds detector geometry information. 
Namely, layer number and tube number are used to generate two separate learnable location embeddings (i.e., vectors of pre-defined size) that are then added to the input embedding.

Therefore, if a hit $x$ located in tube $t$ and layer $l$, has embedding $x_{l,t} \in R^{d_{model}}$, and layer $l$ has embedding $e_l \in R^{d_{model}}$ and tube $t$ has embedding $e_t \in R^{d_{model}}$, then the Transformer encoder input is $z = x_{l,t} + e_l + e_t$.

Instead of a fixed encoding, e.g., sinusoidal, we implement a learnable location encoding for maximum expressive power. 
With learnable encoding, the model has the flexibility to learn optimal positional representations during training \cite{irani2026positional}.

It is worth noting that our implementation of location encoding has already found application in a different task as well: for encoding detector layout information in hit-inputs for a Transformer used for inner detector tracking \cite{caron2026alphahits}.

\begin{figure}[H]
    \centering
    \includegraphics[width=0.8\linewidth]{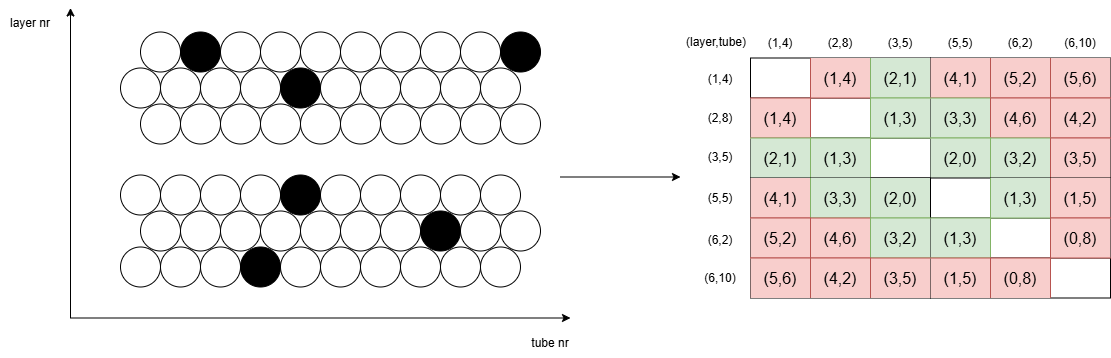}
    \caption{A portion of an MDT station, with black denoting tubes with a recorded hit, and the corresponding distance mask for these hits when the distance thresholds are $T_L = 3, T_T = 3$.}
    \label{fig:distmask_example}
\end{figure}

\paragraph{Distance-based attention mask.} Furthermore, we introduce a locality prior into the model by applying a distance mask to the attention matrix. 
For every pair of hits, the difference in layer number and tube number is calculated. Thus, for hits $hit_{i,j}, hit_{x,y}$, recorded from layer numbers $i, x$ and tube numbers $j, y$ respectfully, we calculate $\Delta LN = abs(\Delta(i, x))$ and $\Delta TN = abs(\Delta(j, y))$. 
If $\Delta LN \geq T_L$ or $\Delta TN \geq T_T$ for some threshold values $T_L, T_T$, the pair of hits $hit_{i,j}, hit_{x,y}$ is considered too far away spatially and thus masked out in the attention matrix. 
Only if two hits are close enough (i.e., $\Delta LN < T_L$ or $\Delta TN < T_T$), they are enabled to attend to each other. A visual example is displayed in Figure \ref{fig:distmask_example}.

\paragraph{Training details.} We train the model for 100 epochs with an early stopping condition with patience of 10 epochs. We make use of the AdamW optimizer, learning rate of 0.001 and ReLU activation function on all layers. Batch size is 64 and the dropout is 0.1. 
The baseline Transformer encoder has only $1\,777$ parameters, and the addition of location encoding increases that number by $N_{layers}\times d_{model} + N_{tubes}\times d_{model}$. For the inner station, that brings the total number of parameters to $1\,777+8\times16 +216\times16=5\,361$. For the middle station, there are $1\,777+6\times16 +336\times16=7\,249$ parameters, and for the outer station the models has $1\,777+6\times16 +432\times16=8\,785$.

Importantly, we utilize a hybrid loss function with weighted hit-level and event-level terms. The hit-level loss is a simple binary cross-entropy loss calculated between the hits' predicted and true class IDs. 
The event-level loss is also binary cross-entropy calculated between the predicted and true event type: 1 for signal-containing and 0 for background-only events. The predicted event type is based on the models' hit-level predictions; if at least one hit was predicted to be signal, the whole event is predicted to be signal. 
The final loss calculation was then experimentally optimized to be:
\[ loss = 0.7\times BCE_{hit} + 0.3\times BCE_{ev ent}\]

The Transformer model and its training and evaluation pipeline are implemented with the Keras framework.

\subsection{Evaluation}\label{eval}
\paragraph{Event-level metrics.}
Given that some events have background hits only, the task of the model is two-fold: recognize whether the event contains a muon track or not, and if it does, identify the corresponding signal muon hits. Since the type of algorithm we focus on would usually find application as the first step of a track reconstruction pipeline, it is crucial that events with no signal are already flagged as such and discarded. Conversely, events that do contain a signal track must have a minimum number of signal hits correctly identified to be passed on to the next stages of the reconstruction pipeline with enough information for, e.g., $p_T$ estimation. Following that, we utilize two main event-level evaluation metrics: \textit{background rejection} and \textit{signal efficiency}. 

Let $N_{FP}(e_s)$ be the number of hits wrongly predicted to originate from a muon (false positives), and $N_{TP}(e_s)$ be the number of hits correctly identified as signal hits (true positives) in station $s$ of event $e$.
We define background rejection as the fraction of background-only events in which $N_{FP}$ is less than $max_{FP}$ in every station, and therefore the event can be rejected. On the other hand, signal efficiency is the fraction of signal-containing events in which $N_{TP}$ is more than $min_{TP}$ in every station, and therefore the event can be processed further in the following steps of the reconstruction pipeline. The two metrics are thus defined as:

\begin{equation}\label{BR}
    \texttt{BR} = \frac{1}{|B|}\sum_{e\in B} N_{FP}(e_{i}) < max_{FP} \cap
    N_{FP}(e_{m}) < max_{FP}  \cap N_{FP}(e_{o}) < max_{FP} 
\end{equation}

\begin{equation}\label{SE}
    \texttt{SE} = \frac{1}{|S|}\sum_{e\in S}  N_{TP}(e_{i}) \geq min_{TP} \cap N_{TP}(e_{m}) \geq min_{TP} \cap N_{TP}(e_{o}) \geq min_{TP} 
\end{equation}
where $B$ is the set of background-only events and $S$ the set of signal-containing events, with $|B|$ and $|S|$ their sizes. $e_i, e_m, e_o$ correspond to the inner, middle and outer stations of the sector.

Obtaining a very high background rejection can come at the cost of the signal efficiency, and vice versa, but we are interested in maximizing both metrics.

\paragraph{Hit-level metrics.} The performance at the level of hits is also significant, as the goal of the algorithm is identifying signal hits and passing them on to follow-up algorithms for further processing. 
Event purity in particular is important: i.e., how much of the background hits are filtered out. 
Thus, we also report on the number of background hits contaminating signal-containing events before and after the Transformer classifier.

\paragraph{Subsequent segment fitting performance.} The signal pattern recognition is the first part to the muon tracking problem, and is followed by fitting a segment through the identified signal hits. 
To assess how well the hits selected by the Transformer support downstream muon track reconstruction, we reconstruct straight-line segments using only the hits classified as signal, and compare them with segments reconstructed from the truth-labeled signal hits. 

The segment fitter used for the evaluation of the hit selection performs a conventional linear regression on the provided hits in a given station. It requires at least three hits on the reconstructed segments. If more than one segment is found compatible with the hits, the segment with maximum number of hits on track and the best $\chi^2$ per degrees of freedom is selected. 
A reconstructed segment is considered matched to the truth segment in that station if its intercept at the station center differs by less than 1~mm and its direction by less than 5~mrad. 
We report the matching efficiency, i.e., the fraction of stations containing a truth segment for which a matching segment is found.
Additionally, the fake rate is calculated as the fraction of stations without a muon in which a segment is still reconstructed by the model.

Note that in the current simulation the drift time is a deterministic function of the true drift radius, with no additional smearing. The resolutions on segment position and direction therefore reflect only the effect of the hit classification (missing and misclassified hits), not the intrinsic station resolution, and we do not quote them as detector performance.

\section{Results}\label{results}
In this section, we showcase the benefit of the utilized distance attention masking and the novel location encoding. 
In total, four sets of models are trained and evaluated:
\begin{itemize}
    \item \textbf{Baseline:} the vanilla Transformer encoder, utilizing a padding attention mask, but no distance mask or location encoding. Its hyperparameters are detailed in the previous section.
    \item \textbf{DistMask Model:} the baseline model with the addition of a distance-based attention mask.
    \item \textbf{LocEnc Model:} the baseline model with the addition of location encoding.
    \item \textbf{DistMask+LocEnc Model:} the baseline model with the addition of both location encoding and the distance-based attention mask.
\end{itemize}
For each setting, one model per station is trained and their outputs are combined for a joint evaluation on a sector level.

\subsection{Hit-level Performance}
\begin{figure}[H]
    \centering
    \includegraphics[width=0.45\linewidth]{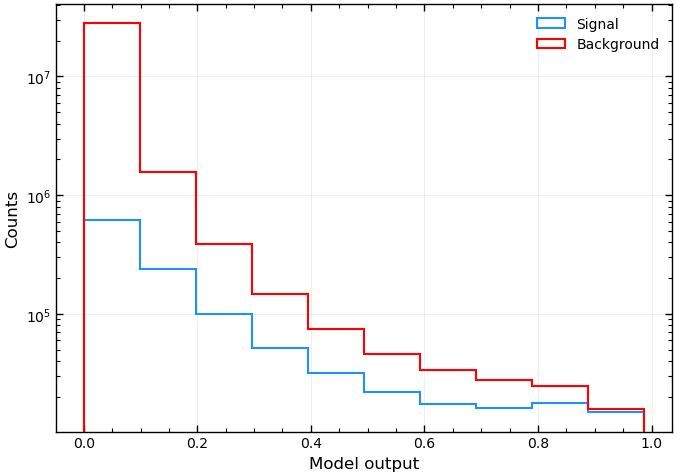}
    \includegraphics[width=0.45\linewidth]{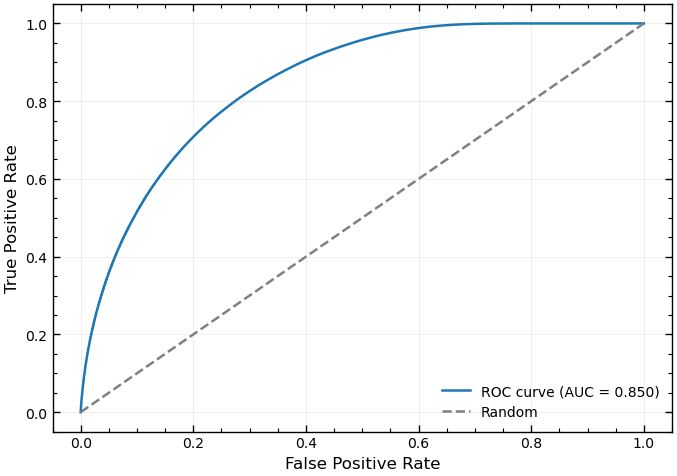}
    \caption{The model outputs and AUC score of the \textbf{Baseline} models.}
    \label{fig:predictions_base}
\end{figure}

\begin{figure}[H]
    \centering
    \includegraphics[width=0.45\linewidth]{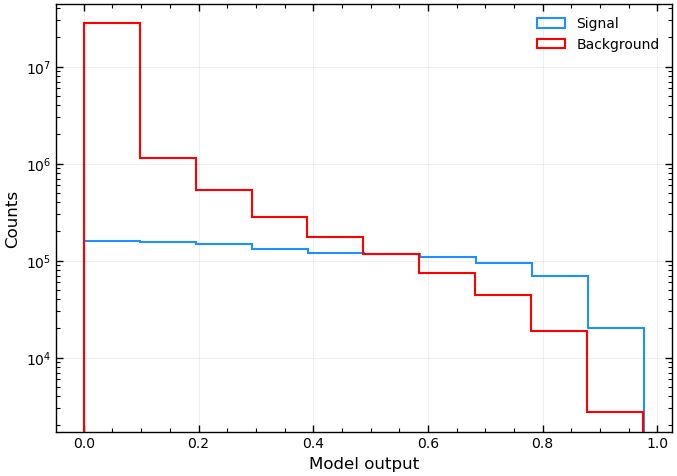}
    \includegraphics[width=0.45\linewidth]{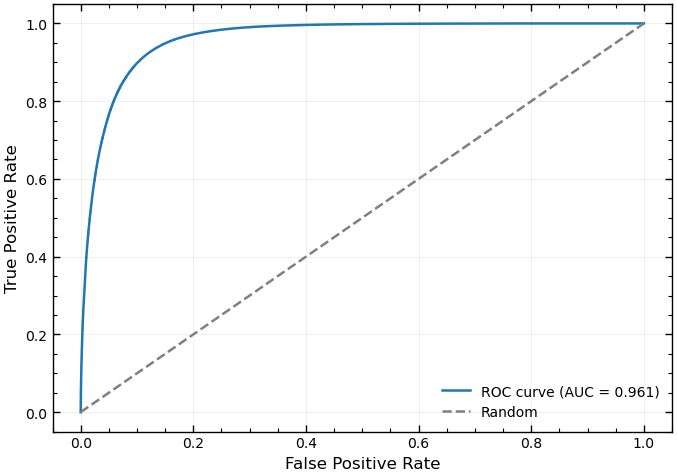}
    \caption{The model outputs and AUC score of the \textbf{DistMask} models.}
    \label{fig:predictions_dm}
\end{figure}

\begin{figure}[H]
    \centering
    \includegraphics[width=0.45\linewidth]{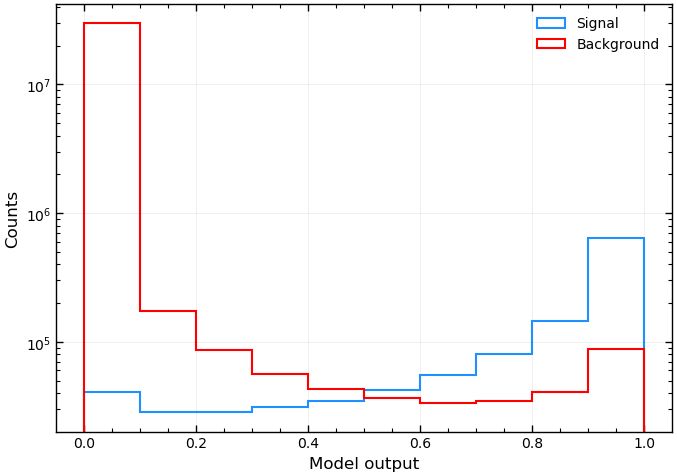}
    \includegraphics[width=0.45\linewidth]{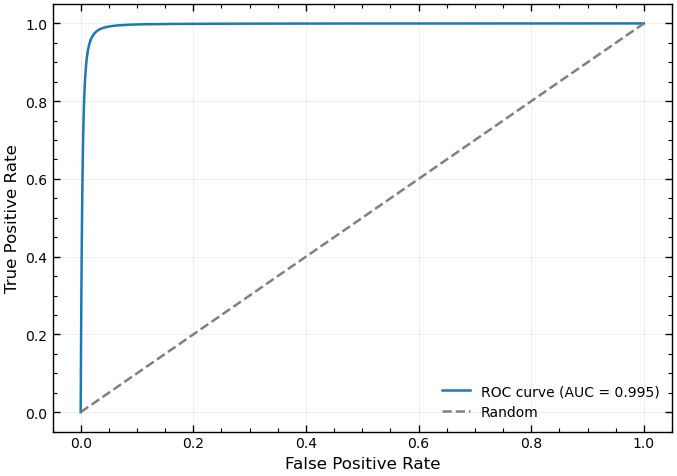}
    \caption{The model outputs and AUC score of the \textbf{LocEnc} models.}
    \label{fig:predictions_le}
\end{figure}

\begin{figure}[H]
    \centering
    \includegraphics[width=0.45\linewidth]{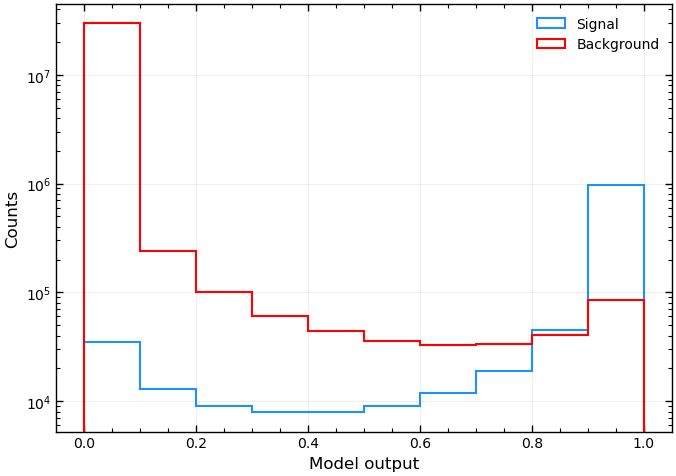}
    \includegraphics[width=0.45\linewidth]{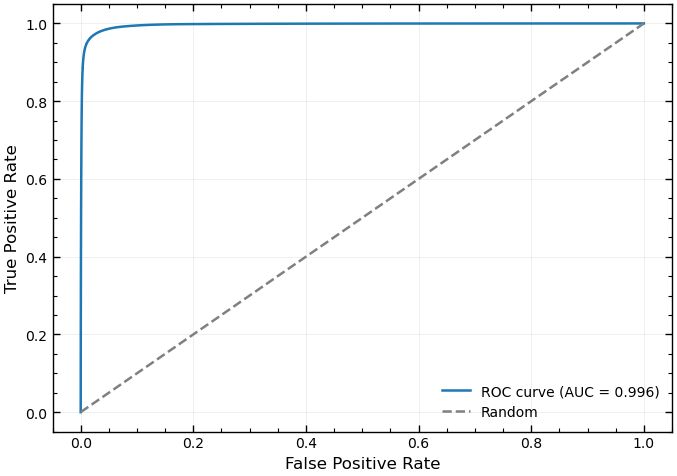}
    \caption{The model outputs and AUC score of the \textbf{DistMask+LocEnc} models.}
    \label{fig:predictions_dmle}
\end{figure}

The models' behaviour is compared in multiple ways. Figures \ref{fig:predictions_base}-\ref{fig:predictions_dmle} present the model predictions and AUC scores on the hit-level for the full sector-events.

Furthermore, Table \ref{tab:signal_purity} summarizes the signal purity of signal-containing events, for the model score threshold that achieves the highest signal efficiency.

\begin{table}[H]
\centering
\begin{tabular}{l|c|cccc}
\multirow{2}{*}{\begin{tabular}[c]{@{}l@{}}Signal\\ Purity\end{tabular}} & \multicolumn{1}{l|}{\multirow{2}{*}{Initial}} & \multicolumn{4}{c}{After Transformer classification} \\ \cline{3-6} 
 & \multicolumn{1}{l|}{} & \multicolumn{1}{l|}{Baseline} & \multicolumn{1}{l|}{DistMask} & \multicolumn{1}{l|}{LocEnc} & \multicolumn{1}{l}{DistMask+LocEnc} \\ \hline
\begin{tabular}[c]{@{}l@{}}Inner\\ station\end{tabular} & 9.3\% & \multicolumn{1}{c|}{18.7\%} & \multicolumn{1}{c|}{38.2\%} & \multicolumn{1}{c|}{68.3\%} & 80.23\% \\ \hline
\begin{tabular}[c]{@{}l@{}}Middle\\ station\end{tabular} & 6.9\% & \multicolumn{1}{c|}{14.4\%} & \multicolumn{1}{c|}{38.8\%} & \multicolumn{1}{c|}{66.9\%} & 79.49\% \\ \hline
\begin{tabular}[c]{@{}l@{}}Outer\\ station\end{tabular} & 5.1\% & \multicolumn{1}{c|}{12.8\%} & \multicolumn{1}{c|}{28.3\%} & \multicolumn{1}{c|}{62.0\%} &  72.88\% \\ \hline
\begin{tabular}[c]{@{}l@{}}\textbf{All}\\\textbf{ stations}\end{tabular} & \textbf{6.9\%} & \multicolumn{1}{c|}{\textbf{15.4\%}} & \multicolumn{1}{c|}{\textbf{34.8\%}} & \multicolumn{1}{c|}{\textbf{65.9\%}} & \textbf{77.7\%} 
\end{tabular}
\caption{Signal purity as the fraction of true signal hits over all hits in the signal-containing event. The purity is reported for the model output threshold at which the highest signal efficiency was achieved. The initial signal purity is calculated on the raw events. Boldface denotes the overall results for the full sector.}
\label{tab:signal_purity}
\end{table}

\subsection{Event-level Performance}
\begin{figure}[H]
    \centering
    \includegraphics[width=0.45\linewidth]{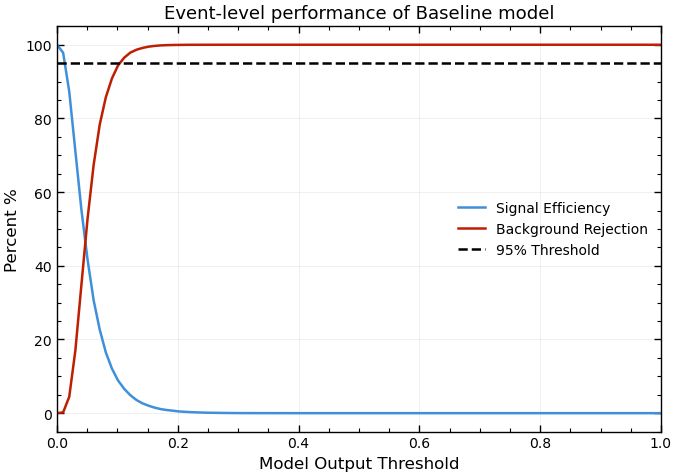}
    \includegraphics[width=0.45\linewidth]{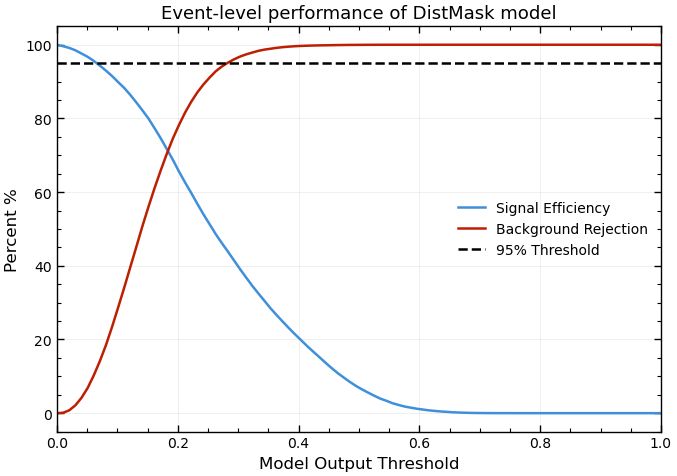}
    \includegraphics[width=0.45\linewidth]{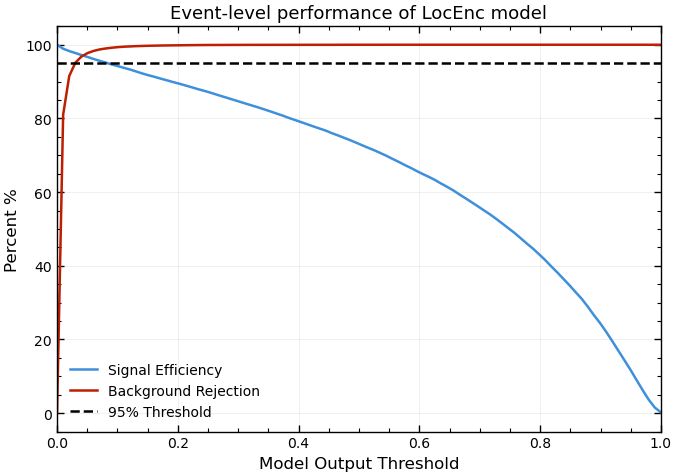}
    \includegraphics[width=0.45\linewidth]{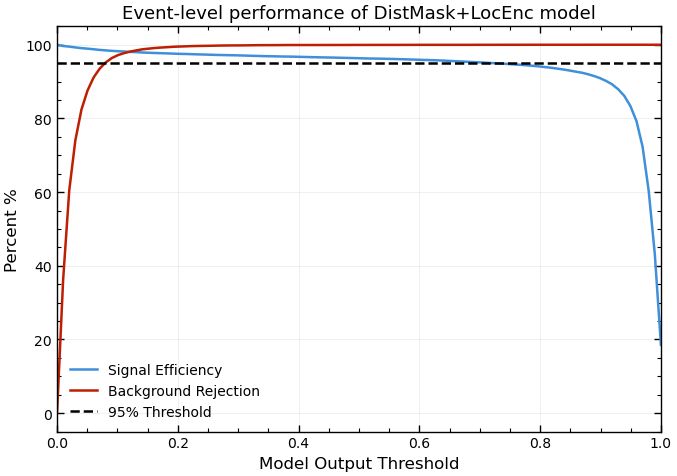}
    \caption{The background rejection and signal efficiency across different model score thresholds for the four sets of models: Baseline, DistMask, LocEnc, DistMask+LocEnc.}
    \label{fig:brse_all}
\end{figure}

The background rejection and signal efficiency as defined in Section~\ref{eval} over the full test sample are presented in Figure \ref{fig:brse_all}. A minimum of $min_{TP}=3$ correctly identified signal hits is needed in every station of every signal-containing event for it to contribute to the signal efficiency score. A maximum of $max_{FP}=3$ background hits wrongly associated to a muon is needed in every station of every background-only event for it to contribute to the background rejection score.
The DistMask+LocEnc models are clearly best-performing, achieving 97.8\% signal efficiency and 98.9\% background rejection at score threshold of 0.15.

\subsection{Segment Reconstruction}
The best-performing architecture, DistMask+LocEnc, is lastly evaluated for downstream segment reconstruction. 
The matching reconstruction efficiency and fake rate per station are included in Table \ref{efficiency}, and obtained at score threshold 0.15 at which also the best combination of background rejection and signal efficiency were calculated. 
The matched efficiency is between 96\% and 99\%, which shows that the hits classified as signal by the model are sufficient to reconstruct segments with high efficiency. The fake rate is strictly less than 5\%, showing that the misclassified background hits only seldom give rise to spurious segments.

The segment reconstruction efficiency is lower in the six-layer stations which is logical since the efficiency is limited by the number of signal hits surviving the threshold. A station is lost once fewer than three signal hits are retained and a six-layer station has less redundancy than the eight-layer one.

\begin{table}[H]
\centering
\begin{tabular}{c|c|c}
 & \begin{tabular}[c]{@{}c@{}}Reconstruction\\ Efficiency\end{tabular} & \begin{tabular}[c]{@{}c@{}}Fake\\ Rate\end{tabular} \\ \hline
\begin{tabular}[c]{@{}c@{}}Inner\\ Station\end{tabular} & 99.4\% & 4.6\% \\ \hline
\begin{tabular}[c]{@{}c@{}}Middle\\ Station\end{tabular} & 96.5\% & 2.1\% \\ \hline
\begin{tabular}[c]{@{}c@{}}Outer\\ Station\end{tabular} & 96.0\% & 3.5\%
\end{tabular}
\caption{The matching efficiency and fake rate obtained after reconstructing segments from the Transformers' signal-predicted hits. A score threshold of 0.15 is used.}
\label{efficiency}
\end{table}

\section{Discussion}\label{discussion}
\paragraph{Results.}
Our experiments clearly visualize the benefits of the physics-informed techniques introduced to boost the Transformer performance. Transformer models in general excel at scale, so with the imposed constraint of compactness, further mechanisms are needed to achieve a high score. The baseline model is outperformed by multiple magnitudes by the models utilizing location encoding and distance masking.

Location encoding, similarly to positional encoding, is meant to introduce information about input order to the model and break the permutation equivariance that Transformers are famous for. While in many tasks permuting the inputs and achieving the same result is desirable, in our particular application, swapping the placements of different hits essentially leads to the creation of a new event with a possibly different signal-background assignment -- an infeasible task for the model to solve, as evident from the low scores of the Baseline models.

The benefit of the distance masking is smaller but also valuable. It ensures that the model has a locality prior instead of relying on it learning that at train time. Our hypothesis for the increased relevance between hits with increased proximity is confirmed with the results.

When it comes to the best-performing model leveraging both location encoding and distance masking, we obtain 98\% signal efficiency and 99\% background rejection, and reconstruct over 96\% of the present muon segments correctly.
These results show great promise for the utilization of the Transformer architecture for muon signal filtering. 
The fake rate of the subsequent segment fitting algorithm is 2-5\%, because a three-hit segment has a single degree of freedom, so a seed pair of background hits and one chance coincidence nearby is enough to form a candidate.
However, several actions can be undertaken to reduce the fake rate without the efficiency suffering. For example, a tighter road-width or $\chi^2$, a requirement that the hits lie in different layers, or a station-dependent score threshold to improve the hit recall in the six-layer stations, since a fake segment in one station is unlikely to be consistent with the segments in other stations.

\paragraph{Generalizability.} 
It is important to note that the proposed model is highly generalizable to other problems. The architecture is minimal and not specific to the ATLAS monitored drift tubes in any meaningful way, making it easily applicable to also straw trackers, silicon strip detectors, or any tracking detector with a layer-based geometry. 
The location encoding and distance attention mask are the two mechanics in the model that do encode the particular detector geometry but in a parametrized way, making them transferable with minimal retraining and retuning. 
This contrasts other approaches in which detector topology is hard-coded (such as graph networks) and an architectural change can be necessary to transfer.

\paragraph{Limitations.}
Although the proposed architecture can be easily applied to other problems, Transformers are highly data driven and will require retraining if applied to a different type of detector or data format. 
Furthermore, the case study presented in this paper is based on a simplified simulated dataset. 
Therefore, certain complexities of real-world data (such as the uneven magnetic field of ATLAS) are not taken into account and could necessitate design modifications for maintaining the high performance.

\paragraph{Future work.}
We do not yet offer an analysis on required resources and latency, so it is a paramount next step to address the feasibility of utilizing the Transformer at trigger time, where its inference must fall below a few microseconds and resources and memory are scarce due to the restrictions imposed by the FPGA \cite{wengler2025upgrade}.
The mechanism necessitating the largest memory and resource consumption is the vanilla attention function with its computational complexity of $O(N^2)$ for an input sequence of $N$ hits. There are a number of possible design modifications to explore with the goal of improving resource usage: for example, utilizing Linear Attention from the Linformer network \cite{wang2020linformer}, or working on smaller windowed events per station. 
Beyond the attention mechanism, techniques to reduce the sequence length of the input, or remove the need for an attention mask by a pre-processing filtering stage are worth exploring.

Another direction for future work is training and evaluation on more realistic data. 
Specifically if the goal is online applications, to fully simulate the recording of hits and their processing, a ``stream"-like dataset must be generated. This would increase the problem complexity given that the beginning and end of different events will be a lot less well-defined.

\paragraph{Conclusions.}
The proposed compact Transformer encoder architecture is shown to solve the task of offline signal filtering in drift tube detectors with high precision. 
Specifically, the novel \emph{location encoding} and \emph{distance-aware attention masking} provide a great advantage over the vanilla Transformer, and show the importance of physics-informed design choices. 
Utilizing these two techniques leads to 98\% signal efficiency and 99\% background rejection with the DistMask+LocEnc model, compared to only 2\% background rejection at 95\% signal efficiency with the vanilla Transformer Baseline. The benefit is clear, and the results on the simulated drift tube dataset are promising for the application of this architecture to more realistic samples and real ATLAS data for offline processing.
In fact, the location encoding introduced here is already being used in a different Transformer applied to tracking \cite{caron2026alphahits}. 

In the next stage of this research, we will focus on quantizing the proposed architecture and optimizing its latency and resource usage with the aim of online trigger applications.

\section*{Acknowledgments}
This work has been funded by the Eric \& Wendy Schmidt Fund for Strategic Innovation through the CERN Next Generation Triggers project under grant agreement number SIF-2023-004.\\
The article has been submitted to APL Machine Learning. After it is published, it will be found at \href{https://publishing.aip.org/resources/librarians/products/journals/}{\underline{Link}}.

\section*{Conflict of Interest Statement}
The authors have no conflicts to disclose.

\section*{Author Contributions}
Nadezhda Dobreva: methodology (lead), data curation (supporting), software (lead), validation (lead), visualization (lead), writing - original draft preparation (lead), writing - review and editing (equal). \\
Stefan Eder: data curation (lead), writing - review and editing (equal). \\
Maria Carnesale: data curation (supporting), supervision (supporting), writing - review and editing (equal). \\
Rimsky Rojas Caballero: supervision (supporting), writing - review and editing (equal). \\
Sascha Caron: conceptualization (equal), supervision (lead), writing - review and editing (equal).\\ 
Verena Martinez Outschoorn: conceptualization (equal), writing - review and editing (equal). \\
Oliver Kortner: conceptualization (equal), validation (supporting), writing - review and editing (equal).

\section*{Data Availability Statement}
The data that support the findings of this study are openly available in Zenodo at \href{https://doi.org/10.5281/zenodo.24940279}{\underline{https://doi.org/10.5281/zenodo.24940279}}, reference number 24940279. 
The code is publicly available  \href{https://github.com/nadiand/muon_transformer}{\underline{in our GitHub repository.}}

\bibliographystyle{unsrt}
\bibliography{references}
\end{document}